\documentclass[aps,pre,showpacs,showkeys, twocolumn,superscriptaddress,
floats,floatfix,preprintnumbers,longbibliography]{revtex4-2}
\usepackage{amssymb,amsmath}
\usepackage{bm,url,graphics,graphicx,subfigure,epsfig,rotating} 
\usepackage{mathrsfs} 
\usepackage{color,soul}
\graphicspath{{./}{Fig/}}
\usepackage{braket}
\usepackage{hyperref}
\usepackage{longtable,booktabs} %
\usepackage[normalem]{ulem}   
\usepackage[dvipsnames, table, xcdraw]{xcolor}
\usepackage{relsize}
\usepackage{tikz}
\usepackage{euler}
\def \SRadd {}
\def \rast {r^{\ast}}
\def \uast {u^{\ast}}
\def \Dast {D_{\rm 0}^{\ast}}
\def \dab {\delta_{\alpha\beta}}
\def \Hdis {\mathcal{H}_{\rm dis}}

\def \Kd   {K_{\rm d}}

\def \rr  {\bm{r}}
\def \qek {q^{\rm 1}}
\def \qdo {q^{\rm 2}}
\def \qtin {q^{\rm 3}}
\def \qchar {q^{\rm 4}}
\def \qqek {\bm{q}^{\rm 1}}
\def \qqdo {\bm{q}^{\rm 2}}
\def \qqtin {\bm{q}^{\rm 3}}
\def \qqchar {\bm{q}^{\rm 4}}

\def \qq     {\bm{q}}

\def \phia {\phi^{\alpha}}
\def \phib {\phi^{\beta}}

\def \Dzero {D_{\rm 0}}
\def \Dp  {D^{\prime}}

\def \half {\frac{1}{2}}

\def \mZ    {\mathcal{Z}}
\def \mH {\mathcal{H}}
\def \mHf {\mathcal{H}_{\rm 4}}
\def \mHQ {\mathcal{H}_{\rm Q}}
\def \mHz {\mathcal{H}_{\rm 0}}
\def \mHo {\mathcal{H}_{\rm 1}}
\def \mHe {\mathcal{H}_{\rm eff}}

\def \mD {\mathcal{D}}

\def \mD   {\mathcal{D}}

\def \ab    {\alpha\beta}

\def \mF {\mathcal{F}}

\def \mP {\mathcal{P}}

\def \kk  {{\bm k}}
\def \vv  {{\bm v}}

\def  \xx  {{\bm x}}
\def  \yy  {{\bm y}}

\def \grad {{\bm \nabla}}

\newcommand{\avg}[1]{\left\langle #1\right\rangle}

\newcommand{\sqb}[1]{\left[ #1\right]}
\newcommand{\navg}[1]{\left\langle #1\right\rangle_{\rm Q}}

\def \dx {\Delta x}

\newcommand{\eq}[1]{~(\ref{#1})}

\newcommand{\Fig}[1]{Fig.~(\ref{#1})}

\newcommand{\bfig}{\begin{figure}}
\newcommand{\efig}{\end{figure}}
\newcommand{\bc}{\begin{center}}
\newcommand{\ec}{\end{center}}
\newcommand{\bea}{\begin{eqnarray}}
\newcommand{\eea}{\end{eqnarray}}

\def \eee     {\bm{e}}

\def \ec     {\eee_{\rm 4}}

\usepackage{graphicx,tikz,microtype}
\usetikzlibrary{decorations.markings,decorations.pathmorphing}

\tikzset{
  wig/.style={red!70!black, thick, decorate,
              decoration={snake, amplitude=1.2pt, segment length=5pt}},
  pl/.style={black, thick},
  sl/.style args={#1:#2}{postaction={decorate, decoration={markings,
      mark=at position #1 with {\draw[black, thick, rotate=#2] (0,-4.5pt)--(0,4.5pt);}}}}
}
\newcommand{\cutline}[4]{
    \draw[thick] (#1,#2) -- (#3,#4);
    
    \pgfmathsetmacro{\midx}{(#1 + #3)/2}
    \pgfmathsetmacro{\midy}{(#2 + #4)/2}
    
    \pgfmathsetmacro{\dx}{#3 - #1}
    \pgfmathsetmacro{\dy}{#4 - #2}
    \pgfmathsetmacro{\len}{sqrt(\dx*\dx + \dy*\dy)}
    
    \pgfmathsetmacro{\nx}{-\dy / \len * 0.15}
    \pgfmathsetmacro{\ny}{\dx / \len * 0.15}
    
    \draw[thick] (\midx + \nx, \midy + \ny) -- (\midx - \nx, \midy - \ny);
}

\tikzset{
  fd/field/.style={draw=black,line width=.65pt,line cap=round},
  fd/disorder/.style={fd/field,dash pattern=on 3pt off 2.4pt},
  fd/cut stroke/.style={draw=black,line width=.8pt,line cap=round},
  fd/one cut/.style={
    postaction={decorate},
    decoration={markings,mark=at position #1 with
      {\draw[fd/cut stroke] (0,-.12)--(0,.12);}}
  },
  fd/two cuts/.style args={#1/#2}{
    postaction={decorate},
    decoration={markings,
      mark=at position #1 with
        {\draw[fd/cut stroke] (0,-.12)--(0,.12);},
      mark=at position #2 with
        {\draw[fd/cut stroke] (0,-.12)--(0,.12);}}
  }
}

\newcommand{\FDBegin}{%
  \begin{tikzpicture}[x=.93cm,y=.93cm,baseline=(fdaxis)]
  \coordinate (fdaxis) at (0,0);
  \path[use as bounding box] (-2,-.95) rectangle (2,1.27);
}
\newcommand{\FDEnd}{\end{tikzpicture}}
\newcommand{\FDScale}{.70}       
\newcommand{\FDLabelDrop}{.87}   

\newcommand{\FDPlace}[5]{%
  \node[anchor=base,inner sep=0pt,outer sep=0pt]
    at (#2,#3) {\scalebox{\FDScale}{\csname Diagram#1\endcsname}};
  \node[anchor=north,inner sep=0pt,align=center,font=\small]
    at (#2,{#3-\FDLabelDrop})
    {\textbf{[#1]}\\[-1pt]{\scriptsize #5}};
  \if\relax\detokenize{#4}\relax
  \else
    \node[anchor=center,inner sep=0pt,font=\large]
      at ({#2-1.50},#3) {$#4$};
  \fi
}

\begin{document} 
\title{The $\phi^4$ model with anisotropic quenched disorder}
\author{Asad Mahdi}
\affiliation{Department of Physics, Aix-Marseille Universit\'e,
  Marseille 13331, France}
\affiliation{UFR de Physique, Universit\'e Paris Cit\'e, Paris 75013, France}
\author{Dhrubaditya Mitra}
\email{dhrubaditya.mitra@su.se}
\affiliation{Nordita, KTH Royal Institute of Technology and
Stockholm University, Hannes Alfv\'ens v\"ag 12, 10691 Stockholm, Sweden}
\date{\today}
\begin{abstract}
  We consider the Landau-Ginzburg $\phi^4$ model with a
  vector quenched disorder that breaks isotropy,
  which is statistically restored after self-averaging.
  We assume that the disorder has a characteristic correlation
  length. We use replica renormalization group (RG) techniques
  to study this model. We find that at one loop order
  additional relevant quartic operators appear.
  After including these operators in RG scheme,
  limiting our calculations to one loop,
  we find a set of beta equations in six dimensional space
  of parameters. In three physical dimensions these
  beta equations have two fixed point, one Gaussian,
  with zero noise and one interacting fixed point
  where the quenched disorder is non-zero.
  The interacting fixed point is not accessible
  by usual epsilon expansion from the Gaussian fixed point
  in four dimensions. 
  The Gaussian fixed point has three relevant directions
  while the interacting fixed point has four relevant
  directions. This suggests that our model has
  a first order phase transition. 
\end{abstract}
\maketitle
The nature of phase transition with frozen impurities
have been studied in different models since the
advent to renormalization group
techniques~\citep{harris1974renormalization, lubensky1975critical,
  khmelnitskii1975second, grinstein1976application, kogan2017replica,
narovlansky2018renormalization},
see also \citep{Stinchcombe1983dilute}, for a review.
Quenched randomness can be introduced into the  basic $\phi^4$ model Hamiltonian
\begin{equation}
  \mH[\phi] =  \int d^dx\left[\frac{r}{2}\phi^2 + 
   \frac{c}{2}\left(\grad\phi\right)^2 + 
   \frac{u}{4!}\phi^4 \right]
\label{eq:mH}
\end{equation}
by adding quenched random fluctuations to $r$, $c$, and $u$.
Such calculation have been done for $M$ component $\phi^4$ model.
In all such calculations we generally start with
the assumption that the noise is self-averaging.
In different models, different scenarios have been
observed: the transition
can be sharp second order~\citep{grinstein1976application},
smeared~\citep{harris1974effect}, or even
first order~\citep{rudnick1976equations, rudnick1978first}. 
In certain cases, set by the Harris criterion,
at criticality self averaging may be lost and different samples
with different realization of quenched noise may
have different
second order critical points~\citep{kinzel1981critical,aharony1996absence}.
Recently, role of quenched disorder in quantum systems
at zero temperature has become a topic
of interest~\citep{narovlansky2018renormalization,
aharony2018renormalization, ganesan2022renormalization}.
In all such calculations introduction of quenched noise
breaks translational invariance of the model.

Here we consider a new kind of quenched randomness,
one which breaks isotropy.
The inspiration comes from models of biological neural networks.
Models of neural networks are cousins of spin models.
In biological neural networks, often the connections
between neurons have a strong preferential direction at small scales
breaking isotropy in addition to other 
disorder which breaks translational invariance. 
The connections between neurons change over very long time scales
-- neuronal plasticity -- they can be considered quenched
noise in short time scales.
In large scale models of neural networks such quenched randomness
is typically ignored~\citep{helias2019statistical, cook2022neural}
except in recent works~\citep{gast2024neural, zang2025renormalization}.
In Ref.~\cite{zang2025renormalization}, one of us
introduced a quenched disorder, that breaks isotropy,
to the Wilson-Cowan model, which is a non-equilibrium
spatio-temporal model with additional white-in-time noise.
It thus behooves us to study the simplest model of
second order equilibrium phase transition with the same
anisotropic quenched disorder. 

We include such a randomness in the $\phi^4$ model by introducing
a new term in the Hamiltonian:
\begin{equation}
  \mH[\phi,\vv] = \mH[\phi] + \int d^dx\left[
    \frac{1}{2}\vv\cdot\grad(\phi^2)\right] 
\label{eq:mH2}
\end{equation}
where the vector random noise $\vv$ has the
following statistics:
\begin{subequations}
  \begin{align}
    \navg{\vv} &= 0 \\
    \navg{v_i(\xx)v_j(\yy)} &= F_{ij}(\xx - \yy) \\
      F_{ij}(\rr) &= D\delta_{ij}f\left(\frac{r}{a} \right)
  \end{align}
\end{subequations}
Here the symbol $\navg{\cdot}$ denotes averaging over the
quenched noise which we assume to be Gaussian and
self-averaging.

Several related techniques have been developed for
statistical mechanics of quenched models~\citep{
harris1974renormalization, lubensky1975critical,
khmelnitskii1975second, grinstein1976application, 
dedominicis1978dynamics, ma1979random, dasgupta1980low,
kogan2017replica, hertz2017path}.
We assume that our system is self-averaging and average
the logarithm of the thermal Partition function ($\mZ$)
over  the quenched noise: $\navg{\ln \mZ}$. 
These thermal and quenched averagings are independent of each other. 
We use the replica renormalization group technique
which is built on the identity
\begin{equation}
  ln \mZ = \lim_{N\to 0} \frac{\mZ^N-1}{N}\/.
\end{equation}
We first take $N$ copies (replicas) of our system
and construct $\mZ^N$ which must be integrated over the
quenched noise. We then interchange the integral
over the thermal and quenched noise, and
obtain an effective replica Hamiltonian,
see section~\ref{sec:model} for details :
\begin{widetext}
\begin{subequations}
  \begin{align}
   \mHe[\phi] &= \half\sum_{\alpha=1,N}\int d^dq\sqb{ \phia(-\qq) \left(r + cq^2 \right)\phia(\qq) } \\
    &+ 
    \sum_{\alpha=1,N}\frac{u}{4!}\int_{1,2,3,4} \phia(\qqek)\phia(\qqdo)\phia(\qqtin)\phia(\qqchar) \\
  &+ \sum_{\alpha,\beta=1,N}\half\int_{1,2,3,4}
  \phia(\qqek)\phia(\qqdo)\qdo_i\mF_{ij}\qchar_j
             \phib(\qqtin)\phib(\qqchar)
  \end{align}
 \label{eq:Hef}
\end{subequations}
\end{widetext}
Next we use standard Wilsonian RG on this model.
Note that quenched averaging has introduced a
term that is fourth order in $\phi$ and
has two factors of momentum.
Thus we do not limit our RG to zero momentum
but calculate up to second order in momentum. 
At one loop order we find that RG generates three additional
operators, see Appendix~\ref{sec:ARG1} for detail,
\begin{subequations}
  \begin{align}
    &\phia(\qqek)\phia(\qqdo)\phib(\qqtin)\phib(\qqchar) \label{eq:M}\\
    &\phia(\qqek)\phia(\qqdo)\qdo_i\delta_{ij}\qchar_j\phia(\qqtin)\phia(\qqchar)
    \label{eq:Dp}\\
    &\phia(\qqek)\phia(\qqdo)\qek_i\qdo_j\delta_{ij}\phib(\qqtin)\phib(\qqchar)
    \label{eq:W}
  \end{align}
  \label{eq:extra}
\end{subequations}
The first term gives a coupling similar to $u$ but not all the
four legs may have the same replica index. 
We separate this into two parts, one for $\alpha = \beta$ which
we absorb in the renormalization of $u$. For $\alpha \ne \beta$
we introduce a new coupling constant $M$.
The second term is similar to the coupling $D$ in the effective
Hamiltonian except all the replica indices are the same.
To take this into account we write
$D = \Dzero\dab + (1-\dab)\Dp$.
The couplings $\Dzero$ and $\Dp$ are renormalized independently.
The term in \eq{eq:W} is also similar to the coupling $D$ except
the two derivatives are on the same replica label.
We introduce this as a new coupling.

Note that if we had added a term $h(\xx)\phi^2(\xx)$ to the
usual $\phi^4$ Hamiltonian where $h(\xx)$ is a quenched
random field and then averaged over $h$ we would have obtained
the operator, \eq{eq:M}, with coupling $M$.    
From this point of view, we demand that $M\ge 0$. 
Similarly the coupling $W$ could have appeared if we had
multiplied the operator $\phi^2$ and $(\grad \phi)^2$ with
two different quenched random fields and had assumed that
the correlation between these two quenched randomness is
not zero. 
Thus $W$ can have any sign. 

The effective Hamiltonian then becomes:
\begin{widetext}

  \begin{subequations}
  \begin{align}
   \mHe[\phi] &= \half\sum_{\alpha=1,N}\int \sqb{ \phia(-\qq) \left(r + cq^2 \right)\phia(\qq) } 
    + 
    \sum_{\alpha=1,N}\frac{u}{4!}\int \phia(\qqek)\phia(\qqdo)\phia(\qqtin)\phia(\qqchar) \nonumber\\
  &+ \sum_{\alpha=1,N}\frac{\Dzero}{2}\int
  \phia(\qqek)\phia(\qqdo)\qdo_i\delta_{ij}\qchar_j
  \phia(\qqtin)\phia(\qqchar) 
  + \sum_{\alpha\ne\beta}\frac{\Dp}{2}\int
  \phia(\qqek)\phia(\qqdo)\qdo_i\delta_{ij}\qchar_j
  \phib(\qqtin)\phib(\qqchar) \nonumber\\
  &+ \sum_{\alpha\ne\beta}\frac{M}{2}\int
     \phia(\qqek)\phia(\qqdo)\phib(\qqtin)\phib(\qqchar) 
     + \sum_{\alpha\ne\beta}\frac{W}{2}\int
\phia(\qqek)\phia(\qqdo)\qdo_i\delta_{ij}\qchar_j\phia(\qqtin)\phia(\qqchar)     
  \end{align}
 \label{eq:Hef1}
  \end{subequations}
Diagrammatically  we represent this Hamiltonian as:

\begin{equation}
\begin{tikzpicture}[x=1cm, y=1cm]


\node[anchor=east] at (0,0) {$\mHe=$};

\draw[pl] (0.3,0) -- (1.0,0);
\node[circle, draw, minimum size=0.5cm] at (1.3,0) {$L$};
\draw[pl] (1.6,0) -- (2.3,0);

\node at (0.3,0.3) {$\alpha$};
\node at (2.3,0.3) {$\alpha$};

\node at (2.65,0) {$\Large{+}$};


\node[circle, draw, minimum size=0.5cm] at (3.8,0) {$u$};

\draw[pl] (4.0,0.2) -- (4.5,0.7);
\draw[pl] (3.6,0.2) -- (3.1,0.7);
\draw[pl] (3.6,-0.2) -- (3.1,-0.7);
\draw[pl] (4.0,-0.2) -- (4.5,-0.7);

\node at (3.2,0.9) {$\alpha$};
\node at (3.2,-0.9) {$\alpha$};
\node at (4.4,0.9) {$\alpha$};
\node at (4.4,-0.9) {$\alpha$};

\node at (4.95,0) {$\Large{+}$};


\draw[thick, fill=white] (6.1,0) circle (0.25cm);
\node at (6.1,0) {$\Dzero$};

\cutline{6.3}{0.2}{6.8}{0.7}
\cutline{5.9}{0.2}{5.4}{0.7}

\draw[pl] (5.9,-0.2) -- (5.4,-0.7);
\draw[pl] (6.3,-0.2) -- (6.8,-0.7);

\node at (5.5,0.9) {$\alpha$};
\node at (5.5,-0.9) {$\alpha$};
\node at (6.7,0.9) {$\alpha$};
\node at (6.7,-0.9) {$\alpha$};

\node at (7.25,0) {$\Large{+}$};


\draw[thick, fill=white] (8.4,0) circle (0.25cm);
\node at (8.4,0) {$\Dp$};

\cutline{8.6}{0.2}{9.1}{0.7}
\cutline{8.2}{0.2}{7.7}{0.7}

\draw[pl] (8.2,-0.2) -- (7.7,-0.7);
\draw[pl] (8.6,-0.2) -- (9.1,-0.7);

\node at (7.8,0.9) {$\alpha$};
\node at (7.8,-0.9) {$\alpha$};
\node at (9.0,0.9) {$\beta$};
\node at (9.0,-0.9) {$\beta$};

\node at (8.4,-1.3) {$\alpha\ne\beta$};

\node at (9.55,0) {$\Large{+}$};


\node[circle, draw, minimum size=0.5cm] at (10.7,0) {$M$};

\draw[pl] (10.9,0.2) -- (11.4,0.7);
\draw[pl] (10.5,0.2) -- (10.0,0.7);
\draw[pl] (10.5,-0.2) -- (10.0,-0.7);
\draw[pl] (10.9,-0.2) -- (11.4,-0.7);

\node at (10.1,0.9) {$\alpha$};
\node at (10.1,-0.9) {$\alpha$};
\node at (11.3,0.9) {$\beta$};
\node at (11.3,-0.9) {$\beta$};

\node at (10.7,-1.3) {$\alpha\ne\beta$};

\node at (11.85,0) {$\Large{+}$};


\draw[thick, fill=white] (13.0,0) circle (0.25cm);
\node at (13.0,0) {$W$};

\cutline{13.2}{0.2}{13.7}{0.7}
\cutline{12.8}{0.2}{12.3}{0.7}

\draw[pl] (12.8,-0.2) -- (12.3,-0.7);
\draw[pl] (13.2,-0.2) -- (13.7,-0.7);

\node at (12.4,0.9) {$\alpha$};
\node at (12.4,-0.9) {$\alpha$};
\node at (13.6,0.9) {$\alpha$};
\node at (13.6,-0.9) {$\alpha$};

\node at (13.0,-1.3) {$\alpha\ne\beta$};

\end{tikzpicture}
\label{eq:Hediag}
\end{equation}
\end{widetext}
Next we do a Wilsonian RG calculation up to one loop for this
problem.
There are few subtleties to be considered.
One, remember that the function $f(r/a)$ is not a power-law
but has a correlation length of $a$.
Under the rescaling step of RG $a$ decreases to zero, thus
we obtain $f(0) = 1$.
The renormalized noise is white-in-space. 

Two, Wilsonian RG of the $\phi^4$ model is done in the
infra-red (IR) limit of $q\to 0$.
In this limit, we expand the corrections to the
Hamiltonian coming from the diagrams, in powers of
momentum $q$ and keep terms up to $q^0$. 
Hence, all diagrams are evaluated with the external momentum set
to zero and renormalization of the coupling constant
$c$ is ignored --  $c$ is typically set to unity.
In our case, two vertices come with
two factors of external momentum. 
If we ignore all corrections with power of momentum
higher than zero we will not obtain any corrections
to the coupling constants $D$ and $W$. 
Thus we use a different scheme.
For $u$ and $M$ we project the symmetrized four-point vertex at
order $q^0$. For $\Dzero, \Dp$ and $W$ and for the kinetic coefficient
$c$, we retain the analytic $O(q^2)$ terms.
In particular, a diagram with
no differentiated external legs can contribute at $q^2$ through an
internal propagator.

Three, we take $N\to 0$ after summing replica indices and rescale the
field and momenta so that in addition to $\Lambda=1$
we also set $c=1$~\citep{Shankar2017quantum}.

\begin{figure}
  \begin{center}
    \includegraphics[width=0.8\columnwidth]{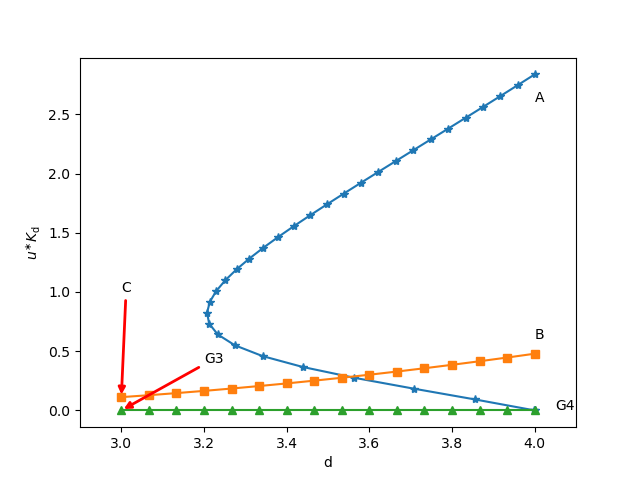}
  \end{center}
  \caption{\label{fig:ustar} Numerically obtained
    fixed point $\uast$ as a function of dimension
    $d$ for many discrete values between $3$ and $4$.
    The ordinate is plotted in units of $\Kd$.
    The three fixed points at $d=4$ are marked by
    A, B, and G4 (Gaussian). The two fixed points
    at $d=3$ are marked by C and G3(Gaussian).
    At some intermediate dimensions there are four fixed points.
    The line connecting B to C and the curve between A and G4
  does not actually cut each other. }
\end{figure}

The details of the calculation, including the complete beta equations
are given  in Appendix~\ref{sec:ARG2}.
If we set $\Dp=M=W=0$ in the right hand side of the beta equations
we obtain a set of three equations
\begin{widetext}
\begin{subequations}
  \begin{align}
   \frac{dr}{d\ell} &= (2-\eta)r + \frac{\Kd}{1+r}\left[\frac{u}{2} -\Dzero\right] \\
   \frac{du}{d\ell} &= (4-d-2\eta)u - \frac{3\Kd}{2(1+r)^2}\left(u-2\Dzero\right)^2 \\
   \frac{d\Dzero}{d\ell}&= (2-d-2\eta)\Dzero 
   + \frac{\Kd}{(1+r)^2}\left[5\Dzero^2  
   +u\Dzero\left(\frac{2(d+2)}{d(1+r)} - \frac{8}{d(1+r)^2} -\frac{5}{2}\right)
   +\frac{u^2}{2}\left(\frac{4}{d(1+r)^2}-\frac{1}{1+r}\right) \right]   
  \end{align}
  \label{eq:betar}
\end{subequations}
\end{widetext}
with $dM/d\ell=dW/d\ell=d\Dp/d\ell=0$.
Here $\Kd = 1/(2\pi)^{d/2}\Gamma(d/2)$, $\eta = -\Kd \Dzero/(1+r)$
and $\Gamma()$ is the Gamma function. 
In other words, there is a subspace ($r$--$u$--$\Dzero$) of the
full six dimensional parameter space which is invariant under
the RG transformation.
If we set $\Dzero=0$ we get back the usual (Gaussian
and Wilson-Fisher) fixed points of the $\phi^4$ model.
Under the usual $\epsilon=4-d$ expansion 
we find that up to order $\epsilon$
both the Gaussian and the Wilson-Fisher fixed points are
unchanged. 
Next, we numerically find the fixed points of
the complete beta equations for dimensions $d=2,3,$ and $4$.
Note that, we have already argued that $M\ge 0$.
The coupling $D$ is comes from auto-correlation
for the noise $\vv$ hence it must also greater than
or equal to zero.  
The stability of the model demands that $u>0$.
Any fixed point that does not satisfy these constrains
is unphysical and is ignored. 
The complete list of numerically determined fixed points are
in table~\ref{tab:fpoints}.
Let us first focus on three dimensions. 
There are two fixed points.
The coupling $M$, $W$ and $\Dp$ are zero at both of them. 
One fixed point is the  Gaussian fixed point,
where $r=u=\Dzero=0$, we mark with G.
Another one where $r, u,$ and $\Dzero$ are nonzero
we call C.
The eigenvalues and eigenvectors of these two fixed points
are given in tables~\ref{tab:eigG} and ~\ref{tab:eigC}
respectively.
The Gaussian fixed point has three stable (irrelevant) and
three unstable (relevant) directions.
The three relevant directions are along $r$, in the $r$--$u$ plane,
and in the $r$--$M$ plane.
Thus in addition to $r$ and $u$, $M$ is relevant perturbation
about the Gaussian fixed point.
In other words, that the invariant sub-space $r$--$u$--$\Dzero$
is not stable under general perturbations.
At the fixed point C there are two stable (irrelevant) and
four unstable (relevant) directions, see table~\ref{tab:eigC}.
The relevant eigenvector has non-zero projections
along all the directions, i.e., all the operators
remain relevant at this fixed point.
\begin{figure}
  \begin{center}
    \includegraphics[width=0.8\columnwidth]{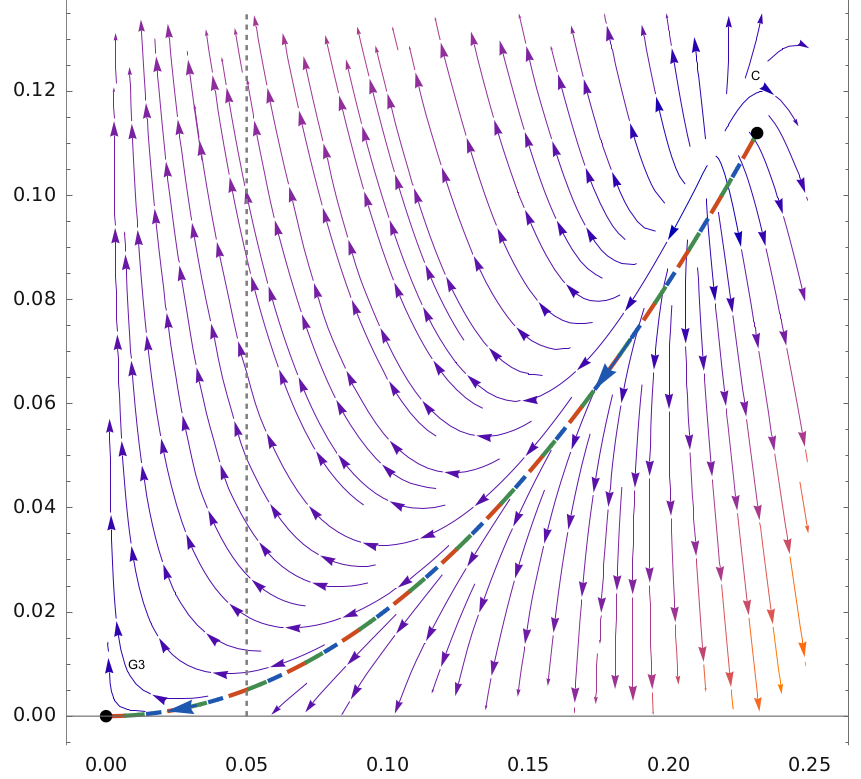}
  \end{center}
  \caption{\label{fig:flow} Numerically obtained RG flow
    in the $\Dzero$--$u$ plane for a fixed value of $r$
    for $d=3$.
    Both the axis are plotted in the units of $\Kd$. }
\end{figure}
In \Fig{fig:flow} we plot the numerically calculated
RG flow in the $\Dzero$--$u$ plane for a fixed value of $r$.
We find that the fixed point C flows towards
the Gaussian fixed point $G$.
To get a clearer picture of the fixed point structure
we try to relate the fixed points in $d=3$ to the
fixed points in $d=4$.
At $d=4$ there are three fixed points, a Gaussian
one, and two more (A and B).
These are also the fixed points
of the complete beta equations, see table~\ref{tab:fpoints}.
To connect the fixed points at $d=4$ to those at $d=3$
we use numerical solutions of the
beta equations in the $r$--$u$--$\Dzero$
subspace, \eq{eq:betar} for several discrete values
of $d$ between $3$ and $4$.
We show the values of $\uast$ as a function of $d$
in \Fig{fig:ustar}.
We remind the reader that,
in the $\phi^4$ model at $d=4$, $G4$ is the only fixed
point, A and B do not exist.
As we go down the dimension G4 splits into two
fixed point one of which becomes the Gaussian
fixed point the corresponds to G3, the other
is the Wilson-Fisher fixed point.
In our model, G4 does split into two fixed point
but the branch that would have been the Wilson-Fisher
merges with the branch from the fixed point A
at approximately $d=3.2$ and does not exist
below this dimension.
The fixed point C which we observe is actually connected
to the fixed point B at $d=4$.
This explains why the fixed point C cannot be accessed
from the Gaussian fixed point G4 by 
using the usual epsilon expansion.
And the fixed point C in three dimension is not connected
to the usual Wilson-Fisher fixed point. 

In summary, in three dimensions, our model has a Gaussian
fixed point, and an interacting fixed point $C$ where
the noise is non-zero.
At this fixed point self-averaging can fail~\citep{aharony1996absence}.
It is necessary to tune four variables to access this fixed
point, i.e., it is a multicritical point.
Under certain perturbations the  trajectories near C can flow
away from C toward the Gaussian fixed point, which is
also unstable along three directions.
Thus the conclusion from RG at one loop order is
that out model may show first order transition~\citep{rudnick1976equations}. 

Several comments are now in order.

One, we have argued that the coupling $M$ has to be positive.
If this condition is relaxed, our model can become unstable which
can be stabilized by including a $\phi^6$ term.
This possibility will be explored in a later calculations.

Two, in Ref~\cite{aharony2018renormalization} the authors
have considered quenched random field $h(\xx)$ that
multiplies any operator in their theory.
This method can adapted for our problem in a straightforward manner. 
They have also considered the noise to be white in space.
We have considered our noise to have a finite correlation
length, which is the realistic condition, and have
shown that under RG it renormalizes into a white-in-space noise.

Three, we obtain two fixed points, one Gaussian and one random.
In our original model we did not have the coupling $M$, $W$
and $\Dp$. Hence it is natural to ask whether these
fixed points are accessible to RG flow if we start
with microscopic models where these couplings are zero.
Numerical calculations show that the Gaussian fixed point is
inaccessible. 

Finally, the most important result of our calculation is that
the presence of quenched anisotropic noise under RG naturally
brings in additional operators which are equivalently to
presence of quenched noise, that breaks translational
invariance, in local transition temperature (the parameter $r$).
Such quenched randomness by itself has been studied
in great detail and the general consensus is that
if the noise does not have long-range
correlations (our case) then there are four
fixed points: an unstable Gaussian fixed point,
the usual Heisenberg fixed point,
an unphysical but stable fixed point,
and a random fixed point~\citep{lubensky1975critical}.
In contrast we get two fixed points, one Gaussian and
one random, both of which are unstable,
which we interpret as first order phase transition. 
Even a small amount of anisotropic quenched noise qualitatively
changes the $\phi^4$ model.

\begin{acknowledgments}
  Part of this work was done when AM was a NORDITA 
  intern in the summer of 2026. 
DM acknowledges the support of the Swedish Research Council Grant
No. 638-2013-9243.
\end{acknowledgments}

%

\clearpage
\onecolumngrid
\appendix
\section{Replica Renormalization Group}
\label{sec:RG}
\subsection{Disorder-averaged effective Hamiltonian}
\label{sec:model}
Our model is defined by the Hamiltonian
\begin{equation}
  \mH[\phi,\vv] = \int d^dx\left[\SRadd{\frac r2}\phi^2 + 
    \frac{\SRadd{c}}{2}\left(\grad\phi\right)^2 +
    \SRadd{\frac{u}{4!}}\phi^4 +
    \tfrac12\vv\cdot\grad(\phi^2)\right]
\label{eq:mH-app}
\end{equation}
We have introduced a vector quenched noise $\vv(\xx)$.
The noise is self-averaging and Gaussian with the following properties
\begin{subequations}
  \begin{align}
    \navg{\vv} &= 0 \\
    \navg{v_i(\xx)v_j(\yy)} &= F_{ij}(\xx - \yy) \\
      F_{ij}(\rr) &= D\delta_{ij}f\left(\frac{r}{a} \right)
  \end{align}
\end{subequations}
In Fourier space, where we will do our renormalization group
calculations, this take the form
\begin{subequations}
  \begin{align}
    \mH[\phi,\vv] &= \mHf[\phi] + \mHQ[\phi,\vv]\/, \\
    \mHf[\phi] &= \mHz[\phi] + \mHo[\phi] \/,\\
    \mHz[\phi] &= \half\int d^dq\sqb{ \phi(-\qq) \left(r + cq^2 \right)\phi(\qq) } \/,\\
    \mHo[\phi] &= 
    \frac{u}{4!}\int_{1,2,3,4} \phi(\qqek)\phi(\qqdo)\phi(\qqtin)\phi(\qqchar) \label{eq:mHo} \/,\\
    \mHQ[\phi,\vv] &=  {\mathrm i}\int_{1,2,3} \phi(\qqtin)v_i(\qqek)\qdo_i\phi(\qqdo)  \label{eq:mHQ}\/,\\
  \text{where}\quad \int_{1,2,3,4}&\equiv \int d^d\qek d^d\qdo d^d\qtin d^d\qchar
    \delta(\qqek+\qqdo+\qqtin+\qqchar) \/,\\
   \navg{v_i(\qq)v_j(\kk)} &= \mF_{ij} = \delta(\qq+\kk)F_{ij}(\qq) \/,\\
  \text{and}\quad  F_{ij}(\qq) &= D\delta_{ij}f\left(qa \right) \/.
  \end{align}
\label{eq:modelq}
\end{subequations}
Here, to avoid proliferation of symbols we have used the
same symbol for a function and its fourier transform.

Let us consider one implementation of the noise $\vv$
and consider the partition function:
\begin{equation}
  \mZ = \int \mD\phi e^{-\mH}
\end{equation}
where we have chosen our units such that the
inverse temperature $T^{-1}=1$.
To calculate all statistical properties of this model
we need to calculate the free energy
\begin{equation}
  \mF = -\ln \mZ
\end{equation}
The averaging over the quenched noise is then performed
by the averaging the free energy. To do this we
use the well-known replica identity
\begin{equation}
  \ln \mZ = \lim_{N\to 0} \frac{\mZ^N - 1}{N}
  \label{eq:replica}
\end{equation}
Thus we consider $N$ replicas of our system each for
one realisation of the noise $\vv$.
Then for each replica calculate the partition function,
take it to the power of $N$, calculate the
right hand side (RHS) \eq{eq:replica},
average over the quenched noise $\vv$.
The limit in \eq{eq:replica} and the averaging over the
quenced noise can be interchanged.
Thus we first consider
\begin{subequations}
  \begin{align}
    \navg{\mZ^N} &= \int \mD\vv \mP(\vv)\prod_{\alpha=1}^N\int
    \mD\phia e^{-\mH[\phia,\vv]}\/, \\
    \text{where}\quad \mP(\vv) &\propto
           \exp-\sqb{\int d^dq \frac{1}{2}v_i(-\qq)
      \mF^{-1}_{ij}(\qq)\SRadd{v_j(\qq)} } \/.
    \label{eq:mP}
    \end{align}
\end{subequations}
Here $\alpha$, the replica index, runs from $1$ to $N$, the number
of replicas. 
We then exchange the integration over $\vv$ with $\phia$
and proceed in the following manner:
  \begin{subequations}
  \begin{align}
    \navg{\mZ^N} &= \int \mD\vv\,\mP(\vv)
      \prod_{\alpha=1}^N\int\mD\phia\,
      exp^{-\mHf[\phia] -\mHQ[\phia,\vv] } \\
          &= \prod_{\alpha=1}^N\int \mD\phia\,
          e^{-\mHf}
        \int \mD\vv\,\mP(\vv)
      \exp\left\{ -\sum_{\alpha=1}^N\mHQ[\phia,\vv] \right\}
\label{eq:ZN}
  \end{align}
\end{subequations}
Using \eq{eq:mP} and \eq{eq:mHQ} we write the integral over $\vv$ as
\begin{equation}
  \int \mD\vv \exp-\sqb{\half\int 
    v_i(-\qq)\mF^{-1}_{ij}(\qq)v_j(\qq) +
      {\mathrm i}\sum_{\alpha=1}^N
      \int_{1,2,3} \phia(\qqtin)v_i(\qqek)\qdo_i\phia(\qqdo) } 
\end{equation}
This is a Gaussian integral over $\vv$ which can be readily performed to
obtain $\exp\{ -\Hdis[\phi] \}$, where
\begin{equation}
  \Hdis[\phi] = \sum_{\alpha,\beta=1}^N\int_{1,2,3,4}
  \half \phia(\qqek)\phia(\qqdo)
        \qdo_i\mF_{ij}\qchar_j
        \phib(\qqtin)\phib(\qqchar)
\label{eq:Hef-app}
\end{equation}
The averaging over the quenched noise has given us an effective
Hamiltonian, $\Hdis$ which is fourth order in $\phi$ and couples
different replicas together.
Substituting it back into \eq{eq:ZN} we obtain 
\begin{equation}
    \navg{\mZ^N} = \int \prod_{\alpha=1}^N\mD\phia
    \exp\sqb{ -\sum_{\alpha}\mHf^{\alpha} - \Hdis[\phi] }
\label{eq:Zfin}
\end{equation}
This is a path integral with two nonlinear terms $\mHo$ and
$\Hdis$, the second of which also couples replicas, and a linear
term $\mHz$ which does \textit{not} couple replicas.

Diagrammatically we write the total Hamiltonian in \eq{eq:Zfin}
as
\begin{equation}
\begin{tikzpicture}[x=1cm, y=1cm]
\node[anchor=east] at (0,0) {$\mHe =$};
\draw[pl] (0.5,0) -- (1.5,0);
\node[circle, draw, minimum size=0.5 cm] at (1.8,0) {$L$};
\draw[pl] (2.1,0) -- (3.1,0);
\node at (0.5,0.3) {${\alpha}$};
\node at (3.1,0.3) {${\alpha}$};

\node at (3.4,0) {$\Large{+}$};

\node[circle, draw, minimum size=0.5 cm] at (5.,0) {$u$};
\draw[pl] (5+0.2, 0.2) -- (5+0.7,0.7);
\draw[pl] (5-0.2, 0.2) -- (5-0.7,0.7);
\draw[pl] (5-0.2, -0.2) -- (5-0.7,-0.7);
\draw[pl] (5+0.2, -0.2) -- (5+0.7,-0.7);
\node at (5-0.6,0.3) {${\alpha}$};
\node at (5-0.6,-0.3) {${\alpha}$};
\node at (5+0.6,0.3) {${\alpha}$};
\node at (5+0.6,-0.3) {${\alpha}$};

\node at (6,0) {$\Large{+}$};

\draw[thick, fill=white] (7,0) circle (0.25cm);
\node at (7,0) {$D$};
\cutline{7.2}{0.2}{7.7}{0.7}
\cutline{6.8}{0.2}{6.3}{0.7}
\draw[pl] (7-0.2, -0.2) -- (7-0.7,-0.7);
\draw[pl] (7+0.2, -0.2) -- (7+0.7,-0.7);
\node at (7-0.6,0.9) {${\alpha}$};
\node at (7-0.6,-0.3) {${\alpha}$};
\node at (7+0.6,0.9) {${\beta}$};
\node at (7+0.6,-0.3) {${\beta}$};
\end{tikzpicture}
\label{eq:Hdiag}
\end{equation}
where the linear operator $L = r + c q^2$. 

\subsection{Wilsonian Renormalization Group}
\subsubsection{First pass}
\label{sec:ARG1}
We use Wilsonian Renormalization Group (RG) to calculate
the infra-red (IR) properties of our
disorder-averaged effective Hamiltonian in \eq{eq:Hdiag}.
At linear order the correlation function is given by
\begin{equation}
  \avg{\phia(-\qq)\phib(\qq)} = \frac{\delta_{\ab}}{r + c q^2}\/,
\end{equation}
because the linear part of the Hamiltonian does not couple
different replicas. 
Following the usual prescription~\citep{Shankar2017quantum,
  Chaikin1998principles} we expand the nonlinear term in
up to one loop and generate the Feynman 
diagrams, see Appendix~\ref{sec:fdiag}.
The model has an ultraviolent (UV) cutoff $\Lambda$.  
The inner lines in the diagrams are integrated over the
fast momentum which lie in shell in the momentum space
from $\Lambda/b$ to $\Lambda$.
The result of this integration is absorbed into the
Hamiltonian by renormalizaing the coupling constants.
The calculation generates additional couplings
of three types:

Case one: consider the diagram G05 in Table~\ref{tab:split-bubbles}.
The diagram has four outer legs with derivatives on two of them
and has two different replica labels, $\alpha$ and $\gamma$
i.e., it is similar to the $D$ vertex.
But it gives different contribution for $\alpha = \gamma$
and $\alpha\ne\gamma$.
This implies that we must write the coupling $D$ in the
form
$D = \Dzero\dab + (1-\dab)\Dp$ and allow $\Dzero$
and $\Dp$ to renormalize independently. 

Case two: consider the diagram G07.
The outer legs have no derivatives on them.
Let us consider the terms which contribute at
order $q^0$ coming from the inner legs.
This introduces a new operator of the form
\begin{equation}
  \phia(\qqek)\phia(\qqdo)\phib(\qqtin)\phib(\qqchar) 
\end{equation}
This operator renormalizes $u$ for $\alpha = \beta$
but for $\alpha\ne\beta$ it is a new operator.
We add this to the effective Hamiltonian with a coupling $M$. 

Case three: consider the diagram G09 in Table~\ref{tab:split-bubbles}.
The diagram has four external legs with derivatives
on two of them.
But unlike the usual $D$ vertex which has the derivatives
on two different replicas here both the derivatives
are on the same replica. Thus this term  is a operator of the form
\begin{equation}
  \phia(\qqek)\phia(\qqdo)\qek_i\qdo_j\delta_{ij}\phib(\qqtin)\phib(\qqchar)
\end{equation}
We add this to the effective Hamiltonian with a new copuling $W$. 

Hence we conclude that we must add three new terms to the
Hamiltonian~\eq{eq:Hdiag} with new coupling constants $M$ and $W$ respectively
and use Wilsonian RG to analyze the new Hamiltonian.

\begin{equation}
\begin{tikzpicture}[x=1cm, y=1cm]


\node[anchor=east] at (0,0) {$\mHe=$};

\draw[pl] (0.3,0) -- (1.0,0);
\node[circle, draw, minimum size=0.5cm] at (1.3,0) {$L$};
\draw[pl] (1.6,0) -- (2.3,0);

\node at (0.3,0.3) {$\alpha$};
\node at (2.3,0.3) {$\alpha$};

\node at (2.65,0) {$\Large{+}$};


\node[circle, draw, minimum size=0.5cm] at (3.8,0) {$u$};

\draw[pl] (4.0,0.2) -- (4.5,0.7);
\draw[pl] (3.6,0.2) -- (3.1,0.7);
\draw[pl] (3.6,-0.2) -- (3.1,-0.7);
\draw[pl] (4.0,-0.2) -- (4.5,-0.7);

\node at (3.2,0.9) {$\alpha$};
\node at (3.2,-0.9) {$\alpha$};
\node at (4.4,0.9) {$\alpha$};
\node at (4.4,-0.9) {$\alpha$};

\node at (4.95,0) {$\Large{+}$};


\draw[thick, fill=white] (6.1,0) circle (0.25cm);
\node at (6.1,0) {$\Dzero$};

\cutline{6.3}{0.2}{6.8}{0.7}
\cutline{5.9}{0.2}{5.4}{0.7}

\draw[pl] (5.9,-0.2) -- (5.4,-0.7);
\draw[pl] (6.3,-0.2) -- (6.8,-0.7);

\node at (5.5,0.9) {$\alpha$};
\node at (5.5,-0.9) {$\alpha$};
\node at (6.7,0.9) {$\alpha$};
\node at (6.7,-0.9) {$\alpha$};

\node at (7.25,0) {$\Large{+}$};


\draw[thick, fill=white] (8.4,0) circle (0.25cm);
\node at (8.4,0) {$\Dp$};

\cutline{8.6}{0.2}{9.1}{0.7}
\cutline{8.2}{0.2}{7.7}{0.7}

\draw[pl] (8.2,-0.2) -- (7.7,-0.7);
\draw[pl] (8.6,-0.2) -- (9.1,-0.7);

\node at (7.8,0.9) {$\alpha$};
\node at (7.8,-0.9) {$\alpha$};
\node at (9.0,0.9) {$\beta$};
\node at (9.0,-0.9) {$\beta$};

\node at (8.4,-1.3) {$\alpha\ne\beta$};

\node at (9.55,0) {$\Large{+}$};


\node[circle, draw, minimum size=0.5cm] at (10.7,0) {$M$};

\draw[pl] (10.9,0.2) -- (11.4,0.7);
\draw[pl] (10.5,0.2) -- (10.0,0.7);
\draw[pl] (10.5,-0.2) -- (10.0,-0.7);
\draw[pl] (10.9,-0.2) -- (11.4,-0.7);

\node at (10.1,0.9) {$\alpha$};
\node at (10.1,-0.9) {$\alpha$};
\node at (11.3,0.9) {$\beta$};
\node at (11.3,-0.9) {$\beta$};

\node at (10.7,-1.3) {$\alpha\ne\beta$};

\node at (11.85,0) {$\Large{+}$};


\draw[thick, fill=white] (13.0,0) circle (0.25cm);
\node at (13.0,0) {$W$};

\cutline{13.2}{0.2}{13.7}{0.7}
\cutline{12.8}{0.2}{12.3}{0.7}

\draw[pl] (12.8,-0.2) -- (12.3,-0.7);
\draw[pl] (13.2,-0.2) -- (13.7,-0.7);

\node at (12.4,0.9) {$\alpha$};
\node at (12.4,-0.9) {$\alpha$};
\node at (13.6,0.9) {$\alpha$};
\node at (13.6,-0.9) {$\alpha$};

\node at (13.0,-1.3) {$\alpha\ne\beta$};

\end{tikzpicture}
\label{app:Hediag}
\end{equation}

\subsubsection{Second pass}
\label{sec:ARG2}
We now perform the second pass of Wilsonian RG with the
effective Hamiltonian in \eq{app:Hediag} with four
quartic vertices with coupling constant $u,D,M,W$.
We write the coupling constant $D$ as
$D = \Dzero \dab + \Dp(1-\dab)$ and allow
both $\Dzero$ and $\Dp$ to renormalize independent. 

The RG program at one loop order is now ready.
The standard Wilsonian techniqe of calculating
integrals on a shell to generate the beta equations
can now be completed.
There are, however, few subtleties to be considered.

One, remember that the function $f(r/a)$ is not a power-law
but has a correlation length of $a$.
Under the rescaling step of RG $a$ decreases to zero, thus
we obtain $f(0) = 1$.
The renormalized noise is white-in-space. 

Two, Wilsonain RG of the $\phi^4$ model is done in the
infra-red (IR) limit of $q\to 0$.
In this limit, we expand the corrections to the
Hamiltonian coming from the diagrams, in powers of
momentum $q$ and keep terms up to $q^0$. 
Hence, all diagrams are evaluated with the external momentum set
to zero and renormalization of the coupling constant
$c$ is ignored --  $c$ is typically set to unity.
In our case, two vertices come with
two factors of external momentum. 
If we ignore all corrections with power of momentum
higher than zero we will not obtain any corrections
to the coupling constants $D$ and $W$. 
Thus we use a different scheme.
For $u$ and $M$ we project the symmetrized four-point vertex at
order $q^0$. For $\Dzero, \Dp$ and $W$ and for the kinetic coefficient
$c$, we retain the analytic $O(q^2)$ terms.
In particular, a diagram with
no differentiated external legs can contribute at $q^2$ through an
internal propagator.

Three, we take $N\to 0$ after summing replica indices and rescale the
field and momenta such that $c=1$~\citep{Shankar2017quantum}.

A complete list of Feynman diagrams
are given in Appendix~\ref{sec:fdiag}. 
\subsection{Beta equations}
\label{sec:beta}

The beta equations are given below. 

\begin{subequations}
\begin{align}
\Kd&=\frac{2\pi^{d/2}}{(2\pi)^d\Gamma(d/2)},\qquad
\eta=-\frac{K_d}{1+r}(\Dzero+W),\label{eq:split-eta}\\
\frac{dr}{d\ell}&=(2-\eta)r+\frac{K_d}{1+r}\left(\frac u2+2M-\Dzero-W\right),\\
\frac{du}{d\ell}&=(4-d-2\eta)u+\frac{K_d}{(1+r)^2}\left[-\frac32(u-2\Dzero)^2+6(2M-W)^2\right],\\
\frac{dM}{d\ell}&=(4-d-2\eta)M+\frac{K_d}{(1+r)^2}\left[(u-2\Dzero)\left(\frac{W}2-M\right)-(2M-W)^2+\frac{(4M+\Dp)^2}{2}\right],\\
\frac{d\Dp}{d\ell}&=(2-d-2\eta)\Dp+\frac{K_d}{(1+r)^2}\left\{\begin{aligned}
&2(\Dp)^2-\frac{(\Dp+2W)^2}{d}-u\Dp+2\Dp W+2\Dp\Dzero\\
&+8M(\Dzero-W)-4W\Dzero-4Mu\left[-\frac1{1+r}+\frac4{d(1+r)^2}\right]\\
&+[8\Dp M+16MW+8M\Dzero+2Wu]\left[-\frac{d+2}{d(1+r)}+\frac4{d(1+r)^2}\right]\\
&+[(\Dp)^2-4(W)^2-4W\Dzero]\left[\frac1d-\frac{d+4}{d(1+r)}+\frac4{d(1+r)^2}\right]
\end{aligned}\right\},\\
\frac{dW}{d\ell}&=(2-d-2\eta)W+\frac{K_d}{(1+r)^2}\left\{\begin{aligned}
&-2M\Dzero+4MW-\frac{uW}2+2\Dzero +2(W)^2\\
&-\frac{(\Dp+2W)^2}{d}-(\Dp)^2-4\Dp M+2\Dp W\\
&-16(M)^2\left[-\frac1{1+r}+\frac4{d(1+r)^2}\right]\\
&-8M\Dp\left[-\frac{d+2}{d(1+r)}+\frac4{d(1+r)^2}\right]-(\Dp)^2\left[\frac1d-\frac{d+4}{d(1+r)}+\frac4{d(1+r)^2}\right]
\end{aligned}\right\},\\
\frac{d\Dzero}{d\ell}&=(2-d-2\eta)\Dzero+\frac{K_d}{(1+r)^2}\left\{\begin{aligned}
&-\frac{5u\Dzero}{2}+5\Dzero^2+2MW-(W)^2-4\Dp M+2\Dp W\\
&+[u^2/2-8(M)^2]\left[-\frac1{1+r}+\frac4{d(1+r)^2}\right]\\
&+[-2u\Dzero+8MW]\left[-\frac{d+2}{d(1+r)}+\frac4{d(1+r)^2}\right]\\
&+2[\Dzero^2-(W)^2]\left[\frac1d-\frac{d+4}{d(1+r)}+\frac4{d(1+r)^2}\right]
\end{aligned}\right\}.
\end{align}
\label{eq:beqn}
\end{subequations}
We numerically find the fixed points of these
beta equations for $d=4$, $3$, and $2$.
We impose the following constraints:
$r>-1$, $u>0$, and $M>0$.
Fixed points which do not satisfy the constrains are rejected
as unphysical. 
The results are shown in Table~\ref{tab:fpoints}.
The couplings $\Dp$, $M$ and $W$ are zero on all the fixed points. 
Let us focus on three dimensions.
There are two fixed points:
(1) A Gaussian fixed point, $G$, where all the couplings are zero.
(2) Another fixed point $C$ where $r$, $u$, and $\Dzero$ are non-zero.
but all other couplings are zero.
The eigenvalues and eigenvectors of the beta equations at these
two fixed points are listed in Tables~\ref{tab:eigG} and \ref{tab:eigC}

\begin{table}[ht]
\caption{\label{tab:fpoints}
Fixed points of the beta equations for $d=4, 3,$ and $2$.
The couplings $M$, $\Dp$ and $W$ are zero at all the fixed points.
The numerical value are known up to a high precision, we quote
just two places after decimal.
}
\centering
\begin{tabular}{c l r r r}
\hline\hline
$d$ & Point & $\rast$ & $\uast\Kd$ & $\Dast\Kd$ \\
\hline
$4$ & $G$   & $0$       & $0$       & $0$       \\
$4$ & $A$   & $-0.33$   & $2.83$    & $0.73$    \\
$4$ & $B$   & $0.11$    & $0.48$    & $0.55$    \\
\hline
$3$ & $G$  &  $0$       & $0$       & $0$       \\
$3$ & $C$  &  $0.07$    & $0.11$    & $0.23$    \\
\hline
$2$ & $G$ & $0$         & $0$       & $0$       \\
\hline
\end{tabular}
\end{table}
\begin{table}[h]
\centering
\caption{\label{tab:eigG}
Eigenvalues ($\lambda$) and right eigenvectors at the Gaussian fixed point $G$
in $d=3$.
Each row gives one eigenvector up to normalization.
The numerical value are known up to a high precision, we quote
two places after decimal.}
\begin{tabular}{c|rrrrrr}
\hline\hline
$\lambda$ & $r$ & $u\Kd$ & $\Dzero\Kd$ & $\Dp\Kd$
          & $M\Kd$ & $W\Kd$ \\
\hline
 $2$ & $1$  & $0$ & $0$ & $0$ & $0$ & $0$ \\
 $1$ & $-1$ & $2$ & $0$ & $0$ & $0$ & $0$ \\
 $1$ & $-2$ & $0$ & $0$ & $0$ & $1$ & $0$ \\
\hline
$-1$ & $1$  & $0$ & $3$ & $0$ & $0$ & $0$ \\
$-1$ & $0$  & $0$ & $0$ & $1$ & $0$ & $0$ \\
$-1$ & $1$  & $0$ & $0$ & $0$ & $0$ & $3$ \\
\hline
\end{tabular}
\end{table}
\begin{table}[t]
\centering
\caption{\label{tab:eigC}
Eigenvalues ($\lambda$) and normalized right eigenvectors at the interacting
fixed point $C$ in $d=3$.
The numerical value are known up to a high precision, we quote
four places after decimal.}
\begin{tabular}{c|rrrrrr}
\hline\hline
$\lambda$ & $r$        & $u\Kd$   &$\Dzero\Kd$&$\Dp\Kd$  & $M\Kd$    & $W\Kd$ \\
\hline
$3.1181$  & $0.6800$  & $0.6972$  & $-0.2268$ & $0$      & $0$       & $0$       \\
$1.9767$  & $0.7449$  & $-0.6662$ & $-0.0347$ & $0$      & $0$       & $0$       \\
$1.7664$  & $0.7853$  & $-0.5964$ & $-0.0867$ & $-0.0592$& $-0.1265$ & $0.0256$  \\
$0.7579$  & $0.1792$  & $0.6883$  & $0.7030$  & $0$      & $0$       & $0$       \\
\hline
$-0.2467$ & $-0.0150$ & $0.0205$  & $0.0219$  & $0.9972$ & $-0.0052$ & $-0.0671$ \\
$-0.2644$ & $0$       & $0$       & $0$       & $1$      & $0$       & $0$       \\
\hline
\end{tabular}
\end{table}
\clearpage
\section{Feynman Diagrams up to one loop}
\label{sec:fdiag}
Here list all the Feynman diagrams, up to one loop order,
with their combinatorial factor and their contributions to
the coupling constats. 
The Greek indices $\alpha,\beta,\gamma,\delta$ label replicas.
The tables use $n=N$ for the number of replicas.
We use the abbreviations:
\begin{equation}
 A =-\frac1{1+r}        + \frac4{d(1+r)^2}\/,\qquad
 B =-\frac{d+2}{d(1+r)} + \frac4{d(1+r)^2}\/,\text{and}\quad
 C = \frac{1}{d}        - \frac{d+4}{d(1+r)}+\frac4{d(1+r)^2}\/.
\end{equation}
Here $Q=\qek+\qdo=-\qtin-\qchar$. For each bubble the columns
labelled external and internal give the orders retained from the
external ticks and the remaining factors. Increments in $u,M$ are
of $q^0$; those in $\Dzero, \Dp$ and $W$ are of order $q^2$.
For a bubble with zero, one, or two differentiated external legs,
the propagator and derivative numerators are expanded to the remaining
second, first, or zeroth momentum order, respectively.
Angular averages are taken only after products of first-order terms have been
retained.

\color{black}
\begin{table*}[p]
\caption{Mass and kinetic one-loop tadpoles.
A $\Dp$ tadpole is zero.
Each contribution from each diagram is multiplied by the factor
$\delta\ell\Kd/(1+r)$.}
\label{tab:split-tadpoles}
\centering
\begin{minipage}[t]{.491\textwidth}\centering\footnotesize
\setlength{\tabcolsep}{1.4pt}

\endgroup
\ReplicaRestoreColumns

\end{document}